\documentclass[prb,twocolumn]{revtex4-2}

\usepackage{graphicx}
\usepackage{dcolumn}
\usepackage{bm}
\usepackage{mathrsfs}
\usepackage{natbib}
\usepackage{amsmath}
\usepackage{amssymb}
\usepackage{Jonasmacros}
\usepackage{mathptmx}
\usepackage{pifont}
\usepackage{times}
\usepackage{txfonts}

\usepackage[usenames,dvipsnames,svgnames]{xcolor}
\usepackage[colorlinks,citecolor=magenta,linkcolor=red]{hyperref}

\renewcommand{\section}[1]{{\it#1 .-- }\ignorespaces}
\renewcommand{\subsection}[1]{{\it#1 .-- }\ignorespaces}

\date{\today} 
\begin{document} 

\title{Tunneling Through a Curved Medium}

\author{Jonas Fransson}
\email{Jonas.Fransson@physics.uu.se}
\affiliation{Department of Physics and Astronomy, Box 524, 751 20, Uppsala University, Uppsala, Sweden}




\begin{abstract}
Tunneling in curved space is considered and it is shown that the wave of the penetrating particle is quantized into infinitely many partial waves which are directly related with the curvature of the tunnel barrier. It is, furthermore, demonstrated that waves connected through a curved space have an associated spin-orbit coupling, which allows for spin-flip scattering in the tunneling process. As a consequence of the non-vanishing spin-orbit coupling, the transmission through a curved tunneling barrier is predicted to show magneto-resistance in the charge flux between perpendicularly oriented ferromagnets. The results are expected to be useful in comprehending the nature of insulating matter with respect to structural chirality.
\end{abstract}

\maketitle 

As one of the basic hallmarks of quantum mechanics, the tunneling phenomenon \cite{ZPhys.40.742,ZPhys.43.805,ZPhys.47.131} stands out since it challenges all physical intuition based on classical physics. Quantum particles penetrate through spatial regions which are forbidden in the classical sense, and since its discovery, the concept of tunneling has greatly contributed to the ways we understand our world is constructed.

For instance, the mechanism that allows protons and neutrons escaping from atoms in $\alpha$-decay \cite{ZPhys.51.204,Nature.122.439,PhysRev.33.127}, electron emission \cite{PhysRev.31.66,PNAS.14.363,ProcRoySocA.119.173}, the glue that binds atoms together to molecules, and enabling particle fluxes between substructures separated by insulating layers \cite{ProcRoySocA.145.523}, are among many phenomena that can be attributed to tunneling. In particular, modern electronic circuits build around the conception that charges tunnel between $n$- and $p$-doped condensed matter \cite{PhysRev.109.603}. Likewise, electrocatalytic reactions would not be possible, was it not for quantum tunneling of electrons between different compounds.

Nevertheless, despite that text-book examples provide ideas about how the tunneling rate through a simple square potential can be conducted, see, e.g., Ref. \citenum{LL3}, discussions about tunneling is often not considered at a deeper level. To my knowledge, there is no account of the properties associated with tunneling in curved spaces, something that pertains to, e.g., chiral media among others.

In this article, it is demonstrated that tunneling through a curved space is a non-trivial process in which the particle experiences changes in the angular momentum. While tunneling in non-curved space can be associated with only forward and backward scattering, tunneling in curved space also involves angular scattering which is related with changes in the angular momentum. The angular changes in the tunneling path lead to that the wave function of an incoming particle is spread out in an infinite number of partial waves, characterized by phase quantization. Each partial wave, moreover, acquires an intrinsic broadening defined by the spatial curvature. Furthermore, for inelastic tunneling processes there is an associated spin-orbit coupling which allows for non-collinear momentum transfer as well as changes in the spin-angular momentum. It is shown that this mechanism is absent in a non-curved space which leads to that spin-angular momentum conservation is unconditional.


\section{Modeling the tunneling current}
Many physical, chemical, biological, and technological contexts comprise tunnel junctions through which quantum particles, e.g., electrons, must penetrate for the sake of fulfilling a desired functionality. The oxygen reduction reaction is an example where electrons are supplied from a donor material to di-oxygen through a tunnel barrier \cite{JACS.142.15386,AngewChem.133.8553,AngewChemIntEd.59.5837,ACSCatal.13.15663,AdvFunctMater.35.2510605,JMaterChemA.14.16463}. Tunnel diodes and metal-insulator-metal junctions \cite{PhysRev.109.603,AdvMater.23.47} for electronic circuits constitute other examples of a deliberate design around the concept of tunneling. Scanning tunneling microscopy \cite{ApplPhysLett.40.178,SurfSci.126.236,RevModPhys.59.615} has become a work horse tool for investigations and characterizations of physical and chemical properties of surfaces, both pristine as well as surfaces impurities. Due to the abundance of examples in nature where tunneling through a barrier is critical, the discussion is initiated by briefly introducing a mathematical formulation pertaining to a rather general set-up of tunneling currents.

A fairly conventional way to model the tunneling current through a tunnel barrier is recognized by formulating in terms of an insulating layer between two electron reservoirs, e.g., metals. A Hamiltonian formulation can be cast in the form
\begin{align}
\Hamil=&
	\Hamil_L+\Hamil_R+\Hamil_T
	,
\end{align}
where $\Hamil_\chi=\sum_{\bfk\in\chi}\psi_\bfk^\dagger\bfE_\bfk\psi_\bfk$, for the left ($\chi=L$) and right ($\chi=R$) reservoir, whereas the tunneling between the two reservoirs is given by $\Hamil_T=\sum_{\bfp\bfq}\psi_\bfp^\dagger\bfv_{\bfp\bfq}\psi_\bfq+H.c.$. In this expression, states in the left (right) reservoir are labelled by $\bfp$ ($\bfq$). The energy spectrum for the electron in the reservoir $\chi$ is captured in the $2\times2$-matrix $\bfE_\bfk=\dote{\bfk}\sigma^0+\bfepsilon_\bfk\cdot\bfsigma$, and the tunneling rate between the two reservoirs is denoted by $\bfv_{\bfp\bfq}$.

Using standard methods, e.g., non-equilibrium Green functions, it is easy to see that the tunneling current is given by the expression ($\delta>0$ infinitesimal)
\begin{align}
J=&
	\frac{2e}{\hslash}
	{\rm sp}\im
	\sum_{\bfp\bfq}
		\bfv_{\bfp\bfq}
\nonumber\\&\times
		\int
		\frac{
			\bfG_\bfq^>(\omega)\bfv_{\bfp\bfq}^\dagger\bfG_\bfp^<(\omega')
			-
			\bfG_\bfq^<(\omega)\bfv_{\bfp\bfq}^\dagger\bfG_\bfp^>(\omega')
		}{\omega-\omega'-i\delta}
		\frac{d\omega}{2\pi}
		\frac{d\omega'}{2\pi}
	,
\end{align}
where $\delta>0$ infinitesimal. The lesser/greater Green functions $\bfG_\bfk^{</>}$ are directly proportional to the density of occupied/unoccupied electron states in the reservoirs. Hence, the two terms in the numerator can be comprehensibly interpreted as density fluxes between the left and right reservoirs.

A computationally accessible formulation of the current rests on the assumption that the reservoirs are in local equilibrium, such that any voltage drop is restricted to the tunnel barrier between the reservoirs. The local equilibrium assumption reduces the lesser/greater Green functions to $\bfG_\bfk^{</>}(\omega)=(\pm i)f_\chi(\pm\omega)[-2\im\bfG_\bfk^r(\omega)]$, where $f_\chi(\omega)=f(\omega-\mu_\chi)$ is the Fermi-Dirac distribution function centered at the electro-chemical potential $\mu_\chi$, whereas $\bfG_\bfk^r$ is the retarded of the electron Green function, giving the density of electron states $\bfrho_\bfk^\chi(\omega)=-2\im\bfG_\bfk^r(\omega)$. The current can, then, be expressed on the form
\begin{subequations}
\label{eq-current}
\begin{align}
J=&
	\frac{2e}{\hslash}
	\int
	\Bigl(
		f_L(\omega)-f_R(\omega')
	\Bigr)
	\calT(\omega,\omega')
	\frac{d\omega}{2\pi}
	\frac{d\omega'}{2\pi}
	,
\label{eq-J}
\\
\calT(\omega)=&
	-{\rm sp}
	\im
	\sum_{\bfp\bfq}
		\frac{
			\bfv_{\bfp\bfq}^\dagger
			\bfrho_\bfp^L(\omega)
			\bfv_{\bfp\bfq}
			\bfrho_\bfq^R(\omega')
		}{\omega-\omega'+i\delta}
	.
\label{eq-T}
\end{align}
\end{subequations}
The current is in this form understood as electrons being transmitted between the reservoirs with probability capture in the transmission coefficient $\calT$, weighted by the voltage bias defined by the difference $f_L-f_R$.

When the transmission coefficient $\calT$ is assumed to only weakly depend on the internal structure of the tunnel barrier, it can be set to $\calT(\omega)\approx\calT$. In effect, the current becomes a linear function of the voltage bias. Questions that arise about this assumption concern, nonetheless, its validity, especially in curved spaces. 


\section{Tunneling rate}
\label{sec-tunnelingrate}
The properties of the transmission is ultimately governed by the tunneling rates $\bfv_{\bfp\bfq}$ which account for the probability for electrons to leak through the classically inaccessible parts of space. Formally, the tunneling rate can be determined from the matrix element $\bra{\bfp}V(\bfR)\ket{\bfq}$, where $\ket{\bfp(\bfq)}$ denotes a state in the left (right) reservoir and where $V(\bfR)$ represents the potential between the reservoirs. 

A complete derivation of the tunneling Hamiltonian $\Hamil_T$ can be initiated by the expression for the energy of the tunneling processes
\begin{align}
\Hamil_T=&
	\int
		\psi_L^\dagger(\bfR)V(\bfR)\psi_R(\bfR)
	d\bfR
	,
\end{align}
where $\psi_{L(R)}$ denotes the field operator for the states in the left (right) reservoir. Expanding these operators in plane waves leads to
\begin{align}
\Hamil_T=&
	\int
		\psi_L^\dagger(\bfp)
		V(\bfR)
		\psi_R(\bfq)
		e^{-i(\bfp-\bfq)\cdot\bfR}
	\frac{d\bfp}{\Omega}
	\frac{d\bfq}{\Omega}
	d\bfR
	.
\end{align}

Henceforth, the situation to be considered is one in which the reservoirs are only coupled through the tunneling domain. Therefore, considering electrons inside the classically inaccessible region with an energy $E<V(\bfr)$, the wave vectors are rewritten according to $\bfk\rightarrow i\bfk$, c.f., Ref. \citenum{LL3}. Then, the above expansion is recast into the form
\begin{align}
\Hamil_T=&
	\int
		\psi_L^\dagger(\bfp)
		v_{\bfp-\bfq}
		\psi_R(\bfq)
	\frac{d\bfp}{\Omega}
	\frac{d\bfq}{\Omega}
	,
\end{align}
where $v_\bfk=\int V(\bfR)e^{\bfk\cdot\bfR}d\bfR$ is the momentum dependent tunneling rate to be further investigated.

\begin{figure}[t]
\begin{center}
\includegraphics[width=\columnwidth]{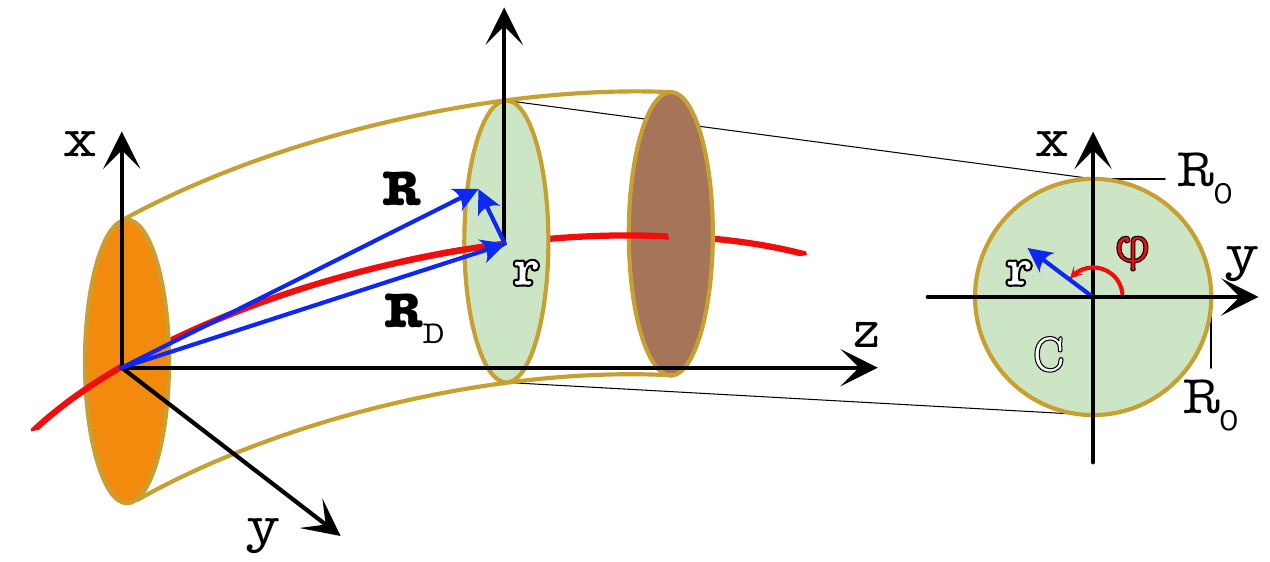}
\end{center}
\caption{Sketch of the curved space in the shape of a helical tube defined in terms of the coordinates $\bfR=\bfR_D+\bfr$. Here, $\bfR_D$ represents the helical twist, with radius $a$ and pitch $\gamma$, and where $\bfr$ is the coordinate in the circular cross section with radius $\bfR_0$.}
\label{fig-geometry}
\end{figure}

The determination of the spatial integral depends of the spatial distribution of the potential $V(\bfR)$. As the present study concerns curved spaces, particularly helical spaces with circular cross sections, the potential is set to be constant $V_0$ within the domain of a helical tube specified by the coordinates
\begin{subequations}
\label{eq-geometry}
\begin{align}
\bfR=&
	\bfR_D+\bfr
	,
\label{eq-R}
\\
\bfR_D=&
	\biggl(
		a\cos\frac{2\pi\gamma z}{L},
		a\sin\frac{2\pi\gamma z}{L},
		z
	\biggr)
	,\ 
	0\leq z\leq L
	,
\label{eq-RD}
\\
\bfr=&
	r
	\Bigl(
		\cos\varphi,
		\sin\varphi,
		0
	\Bigr)
	,\ 
	0\leq r\leq R_0
	,\
	0\leq\varphi\leq2\pi
	,
\label{eq-r}
\end{align}
\end{subequations}
see Fig. \ref{fig-geometry} for an illustration. Here, $a$ and $\gamma\neq0$ designate the radius and pitch of the helix, respectively, and $R_0$ is the radius of the circular cross section. The helicity is defined by the sign of $\gamma$. Clearly, the helical tube reduces to a straight circular cylinder as $a\rightarrow0$.


\subsection{Straight cylinder}
\label{ssec-cylinder}
Before taking on the helical volume, it is instructive to consider the straight cylinder for reference. For a straight cylinder, the coordinate reduces to $\bfR=\bfr+z\hat{\bf z}$, such that, the matrix element is given by
\begin{align}
v_\bfk^\text{cyl}=&
	V_0
	\int_0^L
	\int_C
		e^{rk_\perp\cos(\varphi-\phi_\bfk)+k_zz}
	d\bfR
\nonumber\\=&
	2\pi
	V_0R_0^2L
	\frac{I_1(R_0k_\perp)}{R_0k_\perp}
	\frac{e^{k_zL}-1}{k_zL}
	.
\label{eq-vkcyl}
\end{align}
In this expression, $I_n(x)$ is the $n$:the modified Bessel function, whereas $k_\perp=|(k_x,k_y,0)|$, and $\tan\phi_\bfk=k_y/k_x$.

Tunneling through the cylinder includes both elastic ($\bfk=0$) and inelastic ($\bfk\neq0$) processes, which is natural since there is nothing \emph{a priori} that prevents scattering between states with different momenta. Despite that inelastic scattering is included in this matrix element, there is no angular change between states with different momenta. In other words, there is a uniquely defined tunneling path for each wave vector $\bfk$. Moreover, the tunneling involves only forward and backward scattering, something which has a profound impact on the tunneling associated spin-orbit coupling considered below.


\subsection{Helical tube}
\label{ssec-helix}
Whereas the straight cylinder has no angular dependence in the tunneling rate, the situation is qualitatively different for a helical tube. With the geometry specified as in Eq. \eqref{eq-geometry}, the matrix element $v_\bfk$ is given by
\begin{subequations}
\begin{align}
v_\bfk=&
	V_0
	\int_0^L
	\int_\text{C}
		e^{rk_\perp\cos(\varphi-\phi_\bfk)
			+ak_\perp\cos(2\pi\gamma z/L-\phi_\bfk)+k_zz}
	d\bfr
	dz
\nonumber\\=&
	2\pi V_0R_0^2L
	\frac{I_1(R_0k_\perp)}{R_0k_\perp}
	\sum_{n\in\mathbb{Z}}
		I_n(ak_\perp)
		w_n(\bfk)
\label{eq-vk}
\\=&
	v_\bfk^\text{cyl}
	+
	4\pi V_0R_0^2L
	\frac{I_1(R_0k_\perp)}{R_0k_\perp}
	\re
	\sum_{n\in\mathbb{N}}
		I_n(ak_\perp)
		w_n(\bfk)
	,
\label{eq-vkres}
\end{align}
\end{subequations}
where $w_{n\bfk}=(e^{k_zL-in2\pi\gamma}-1)e^{in\phi_\bfk}/(k_zL-in2\pi\gamma)$.
The expression in Eq. \eqref{eq-vkres} provides an intuitive decomposition of the tunneling rate in terms of the cylindrical geometry, $v_\bfk^\text{cyl}$, and the deviations from this caused by the curved space.

This expression clearly shows that the tunneling rate through the helical tube depends strongly on the scattering angle $\phi_\bfk$ between states with different momenta. This is a consequence of the broken inversion symmetry in the helical domain. Then, since the angular distribution of the momentum $\bfk$ is also connected to the helical winding around the longitudinal ($z$-) axis, the angular average is not fully compensated as in the straight cylinder. The deeper meaning with this connection, the helical winding around the longitudinal axis, is that the momenta of the incoming and outgoing waves do not have to be collinear; which is unconditional in the straight cylinder. There is, hence, good reason to consider the spin-orbit coupling associated with the tunneling.

Before moving on, however, it is important to notice that the momentum $\bfk$ of incoming electron is redistributed in an infinite number of partial waves, each characterized by phase quantization. Each such partial wave, moreover, acquires a non-vanishing intrinsic broadening which is defined by the spatial curvature; helical pitch $\gamma$. Hence, a simple spatial curvature renders a non-trivial phase distribution of the tunneling rate which can be expected to generate interference between the partial waves.


\section{Tunneling spin-orbit coupling}
\label{sec-SOC}
In the absence of time-dependent magnetic fields, the spin-orbit coupling within the potential $V(\bfr)$ is defined by
\begin{align}
H_\text{SOC}=&
	\xi
	\bfsigma
	\cdot
	\Bigl(
		\nabla V(\bfr)\times\bfp
	\Bigr)
	,
\end{align}
where $\xi=1/4c^2$ and $\bfp=(-i)\nabla$ in atomic units. Using the same approach as in the above, the tunneling rate associated with the spin-orbit coupling can be defined as
\begin{align}
\bfv_{\bfp\bfq}=&
	i
	\xi
	\int_0^L
	\int_C
		\nabla V(\bfR)\times\bfq
		e^{\bfp\cdot\bfR}
	d\bfR
	=
	i\xi
	v_{\bfp-\bfq}
	\bfp\times\bfq
	.
\end{align}

This result suggests that there is a spin-orbit coupling across the tunnel junction for processes such that $\bfp-\bfq\neq0$. Moreover, these processes have to include a non-collinear momentum transfer in the tunneling, since only these processes fullfil the requirement $\bfp\times\bfq\neq0$. In effect, this momentum transfer involves a change in the electronic spin angular momentum, hence, the tunneling is not simply a spin-conservative process.

By contrast, comparing the expressions for the helical tube and the straight cylinder, it can be deduced that tunneling in the straight cylinder is unconditionally spin-conservative. The tunneling does not involve any changes in the direction of the momentum. In other words, the momentum transfer is always collinear and, hence, there cannot be any spin angular momentum transfer in the tunneling process. In conclusion, then, there is no spin-orbit coupling for states across a straight cylindrical tunnel junction.


\section{Transmission}
\label{sec-transmission}
The non-trivial tunneling rate associated with the helical tube have consequences for how the tunneling current should be interpreted. To this end, the transmission is analyzed with respect to spin-independent and spin-dependent components by noticing that any $2\times2$-matrix $\bfA$ can be expanded as $\bfA=A_0\sigma^0+\bfA_1\cdot\bfsigma$, where $A_0={\rm sp}\bfA/2$ and $\bfA_1={\rm sp}\bfsigma\bfA/2$ capture the charge and spin properties, respectively. Accordingly, then set
\begin{subequations}
\begin{align}
\bfv_{\bfk\bfk'}=&
	v_{\bfk-\bfk'}\sigma^0+\bfnu_{\bfk\bfk'}\cdot\bfsigma
	,
\\
\bfG_\bfk=&
	G_{0\bfk}\sigma^0+\bfG_{1\bfk}\cdot\bfsigma
	.
\end{align}
\end{subequations}

Effecting the trace over the product $\bfv_{\bfp\bfq}\bfG_\bfq\bfv_{\bfp\bfq}^\dagger\bfG_\bfp$ leads to that the transmission defined in Eq. \eqref{eq-T} can be decomposed into the sum $\calT=\sum_m\calT_m$, $m=0,1,2$, where
\begin{subequations}
\label{eq-T012}
\begin{align}
\calT_0=&
	2\sum_{\bfp\bfq}
		|v_{\bfp-\bfq}|^2
		\Bigl(
			\rho_{0\bfp}^L\rho_{0\bfq}^R
			+
			\bfrho_{1\bfp}^L\cdot\bfrho_{1\bfq}^R
		\Bigr)
\label{eq-T0}
\\
\calT_1=&
	4\xi
	\sum_{\bfp\bfq}
		|v_{\bfp-\bfq}|^2
		(\bfp\times\bfq)
		\cdot
		\Bigl(
			\bfrho_{1\bfp}^L\times\bfrho_{1\bfq}^R
		\Bigr)
\label{eq-T1}
\\
\calT_2=&
	2\xi^2
	\sum_{\bfp\bfq}
		|v_{\bfp-\bfq}|^2
		\biggl(
			|\bfp\times\bfq|^2
			\Bigl(
				\rho_{0\bfp}^L\rho_{0\bfq}^R
				-
				\bfrho_{1\bfp}^L\cdot\bfrho_{1\bfq}^R
			\Bigr)
\nonumber\\&
			+
			2
			\bfrho_{1\bfp}^L\cdot(\bfp\times\bfq)(\bfp\times\bfq)\cdot\bfrho_{1\bfq}^R
			\Big)
		\biggr)
\label{eq-T2}
\end{align}
\end{subequations}
Here, the notation $\rho_{0\bfk}^\chi(\omega)=-2\im G_{0\bfk}^r(\omega)$ and $\bfrho_{1\bfk}^\chi(\omega)=-2\im\bfG_{1\bfk}^r(\omega)$ has been introduced for the electron charge and spin density of states, respectively.

The transmission depends on the tunneling rate as $|v_\bfk|^2$ and it is, therefore, interesting to analyze the properties of the rate with respect to the helicity $\gamma$. In this notation, $|v_\bfk|^2=\calA_\bfk(\sum_n|x_{n\bfk}|^2+\sum_{m\neq n}x_{m\bfk}x_{n\bfk}^*)$, $\calA_\bfk=2\pi V_0R_0^2LI_1(R_0k_\perp)/R_0k_\perp$, $x_{n\bfk}=I_n(ak_\perp)w_{n\bfk}$, where the first sum, $\sum_n|x_{n\bfk}|^2$, is even with respect to the helicity $\gamma$, whereas the second sum, $\sum_{m\neq n}x_{m\bfk}x_{n\bfk}^*$, is odd and, thereby, helicity specific. Since the modified Bessel function $I_n(x)$, $x\in\mathbb{R}$, is a real function, the first conclusion follows from the identity
\begin{align}
|w_{n\bfk}|^2=&
	\left|
		\frac{e^{k_zL-in2\pi\gamma}-1}{k_zL-in2\pi\gamma}
	\right|^2
	=
	\frac{e^{2k_zL}-2e^{k_zL}\cos n2\pi\gamma-1}{(k_zL)^2+(n2\pi\gamma)^2}
	.
\label{eq-wabs}
\end{align}

The second conclusion follows from the observation that $x_{-m\bfk}=x_{m\bfk}^*$, such that
$x_{m\bfk}x_{n\bfk}^*+x_{-m\bfk}x_{-n\bfk}^*=2\re{x_{m\bfk}x_{n\bfk}^*}$ and $2\re{x_{m\bfk}x_{n\bfk}^*}+2\re{x_{n\bfk}x_{m\bfk}^*}=4\re{x_{m\bfk}x_{n\bfk}^*}$, for any pair $0<m<n$, hence, $\sum_{m\neq n}x_{m\bfk}x_{n\bfk}^*=4\re\sum_{0<m<n}x_{m\bfk}x_{n\bfk}^*$. The last observation makes it meaningful to assign the symmetric $S_{mn\bfk}(\gamma)=\re[(x_{m\bfk}x_{n\bfk}^*)(\gamma)+(x_{m\bfk}x_{n\bfk}^*)(-\gamma)]/2$ and anti-symmetric $A_{mn\bfk}(\gamma)=\re[(x_{m\bfk}x_{n\bfk}^*)(\gamma)-(x_{m\bfk}x_{n\bfk}^*)(-\gamma)]/2$ compositions, for $m,n>0$. It is readily noted that $A_{mn\bfk}$ is non-vanishing, giving $\re[(x_{m\bfk}x_{n\bfk}^*)(\pm\gamma)]=S_{mn\bfk}\pm A_{mn\bfk}$. Consequently, given the wave vector $\bfk$, the tunneling rate depends on the helicity ($\pm\gamma$) for transferring an electron through the curved barrier. Hence, for any given pair of momenta $\bfp$ and $\bfq$, the tunneling rate depends on the helicity of the barrier.

For reservoirs in which the density of electron states $\bfrho_\bfk^\chi$ depends weakly on the wave vector, it is justified to set $\bfrho_\bfk^\chi\approx\bfrho_{\bfk_F}^\chi$, where $\bfk_F$ is the Fermi vector. This observation is useful in the following discussion since it decouples the angular parts of the momentum summations.

The mixing of partial waves, represented by the product $x_{m\bfk}x_{n\bfk}^*$, physically corresponds to exchange of angular momentum between the waves that couple within the tunnel barrier. However, this exchange is only possible whenever the electronic structures on both sides of the barrier are magnetically anistropic; have a non-trivial spin-texture. Indeed, for magnetically trivial electronic structures, only the contributions to the transmission $\calT$ proportional to $\rho_{0\bfp_F}^L\rho_{0\bfq_F}^R$ are non-vanishing. Under those conditions, the transmission depends on the geometry of the tunnel barrier as $|v_{\bfp-\bfq}|^2$, which has an even helicity dependence.

It should be noticed that the transmission $\calT_0$ captures the Julliere tunnel magnetoresistance \cite{PhysLettA.54.225}, which is obtained by setting ferromagnets on each side of the junction. The product $\bfrho_{1\bfp}^L\cdot\bfrho_{1\bfq}^R$ is, then, either positive of negative depending on whether the magnetizations to the left and right are aligned parallel or anti-parallel with one another.

Here, a novel type of magnetoresistance which is only available for chiral tunneling structures is predicted. As such, ferromagnetic reservoirs break the symmetry of the transmission with respect to the helicity, as captured in the transmissions $\calT_{1,2}$. This conclusion can be understood by setting $\bfE_\bfk=\dote{\bfk}+\bfepsilon_\chi\cdot\bfsigma$, where $\dote{\bfk}$ defines the energy dispersion whereas $\bfepsilon_\chi$ is the band off-set in a Stoner like picture. Consider, for instance, the transmission $\calT_1$ which involves the product $|v_{\bfp-\bfq}|^2(\bfp\times\bfq)\cdot(\bfepsilon_L\times\bfepsilon_R)$. Hence, setting $\bfrho_{1F}=(\rho_{xF},\rho_{yF},\rho_{zF})=\bfrho_{1\bfp_F}^L\times\bfrho_{1\bfq_F}^R$, $\bfk=\bfp-\bfq$, $x_{m\bfk}=y_{m\bfk}e^{im\phi_\bfk}$, and integrating out the angular parts of the momenta give
\begin{align}
\int_0^{2\pi}&
	|v_\bfk|^2
	(\bfk\times\bfq)
	\cdot
	\bfrho_{1F}
	\frac{d\phi_\bfk}{2\pi}
	\frac{d\phi_\bfq}{2\pi}
	=
\nonumber\\=&
	\calA_\bfk^2
	k_\perp
	q_z
	\sum_{mn}
		\begin{pmatrix}
			\im[y_{m\bfk}y_{m+1\bfk}^*]
			\\
			-\re[y_{m\bfk}y_{m+1\bfk}^*]
			\\
			0
		\end{pmatrix}
		\cdot
		\bfrho_{1F}
	,
\label{eq-phikint}
\end{align}

The result in Eq. \eqref{eq-phikint} demonstrates that tunneling through the helical barrier involves processes which mix the partial waves differing in their angular momenta by $2\pi\gamma$. Moreover, $y_{m\bfk}$ depends on the helicity as $\re[y_{m\bfk}(-\gamma)]=\re[y_{m\bfk}(\gamma)]$ and $\im[y_{m\bfk}(-\gamma)]=-\im[y_{m\bfk}(\gamma)]$ which implies that the real part of the product $y_{m\bfk}y_{m+1\bfk}^*$ is even with respect to the helicity whereas its imaginary part is odd. Hence, the difference $\Delta\calT=\calT(\gamma)-\calT(-\gamma)$ is, to linear order in the spin-orbit coupling parameter $\xi$, given by
\begin{align}
\Delta\calT=&
	4\xi
	q_c^2
	\rho_{xF}
	\im
	\sum_m
		\int_\calS
			\calA_\bfk^2
			k_\perp
			y_{m\bfk}y_{m+1\bfk}^*
		\frac{k_\perp dk_\perp dk_z}{\calS}
	,
\label{eq-DeltaT}
\end{align}
where $q_c$ is an upper momentum cut-off and $\Omega=\calS\times[0,2\pi]$.

\begin{figure}[t]
\begin{center}
\includegraphics[width=\columnwidth]{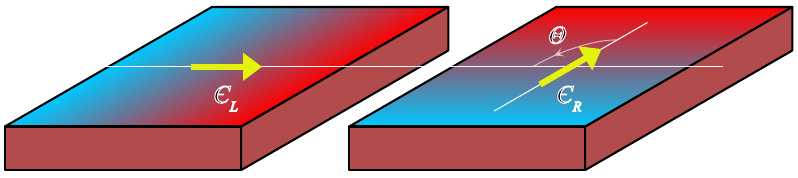}
\end{center}
\caption{Configuration of the magnetizations in the left and right reservoir for the maximum effect of the tunneling through the curved space.}
\label{fig-MR}
\end{figure}

As the variation of the transmission with changing helicity may be difficult to verify experimentally, a conceptually simpler set-up is offered by instead varying the orientation of $\bfrho_{1F}=\bfrho_{1\bfp_F}^L\times\bfrho_{1\bfq_F}^R$. In the Stoner picture, setting $\bfrho_{1\bfk}^\chi=\sum_{s=\pm1}s\rho_{s\bfk}^\chi\bfepsilon_\chi$, leads to $\bfrho_F=(\rho_{+\bfp_F}^L-\rho_{-\bfp_F}^L)(\rho_{+\bfq_F}^R-\rho_{-\bfq_F}^R)\bfepsilon_L\times\bfepsilon_R=(\rho_{+\bfp_F}^L-\rho_{-\bfp_F}^L)(\rho_{+\bfq_F}^R-\rho_{-\bfq_F}^R)|\bfepsilon_L\bfepsilon_R|\hat{\bf n}\sin\theta$, which emphasizes the function of the ferromagnetic reservoirs. Here, $\theta$ is the angle between $\bfepsilon_L$ and $\bfepsilon_R$ and $\hat{\bf n}=\bfrho_{1F}/|\bfrho_{1F}|$. By rotating the magnetization of one of the reservoirs around an axis perpendicular to the magnetization, hence, varying the angle $\theta$, the transmission is oscillatory modulated with the period $\pi$. Hence, the total transmission is predicted to acquire the functional form
\begin{align}
\calT(\gamma)=&
	\tau_{00}
	+
	\tau_{01}\cos\theta
	+
	\tau_1(\gamma)\sin\theta
\nonumber\\=&
	\tau_{00}
	+
	t_1(\gamma)\sin[\theta+\eta(\gamma)]
	,
\end{align}
where $\calT_0=\tau_{00}+\tau_{01}\cos\theta$, $\calT_1(\gamma)=\tau_1(\gamma)\sin\theta$, $t_1(\gamma)=\sqrt{\tau_{01}^2+\tau_1^2(\gamma)}$, and $\tan\eta(\gamma)=\tau_{01}/\tau_1(\gamma)$. The important, as well as novel, feature with this functional form of the magnetoresistance is, that perpendicular alignment of the magnetizations are not degenerate with respect to the helicity. From the angular variations in the magnetoresistance measured for tunnel barriers with different helicity, should enable discrimination between the helicity of the barriers.

The maximal difference is obtained whenever the ferromagnets are perpendicularly oriented to one another, see Fig. \ref{fig-MR}. Parallel magnetizations, on the other hand, leads to that $\calT_1=0$, for which the transport properties for barrier with different helicity are indistinguishable.

More importantly, nonetheless, is that the magnetoresistance enables a way to distinguish between tunneling barriers with different helicity, as indicated by Eqs. \eqref{eq-wabs} and \eqref{eq-phikint}. This property is directly connected with the odd character of $\im[y_{m\bfk}y_{m+1\bfk}^*]$ as function of the helicity $\gamma$. Consequently, the non-vanishing difference captured in Eq. \eqref{eq-DeltaT} indicates that the magneto-resistances for positive and negative helicity differ in their phases by $\pi$. In this sense, one may interpret the magnetoresistance as enantiospecific.




\section{Summary and Conclusion}
\label{sec-conclusion}
In summary, it has been shown that tunneling through curved space is a non-trivial process. Indeed, it was shown that an incoming particle beam characterized by a single momentum is scattered into an outgoing beam with an infinite number of quantized momenta. The exact nature of the quantization is determined by the tunneling geometry. By means of a concrete shape in the form of a helical tube, it was demonstrated that the quantization is governed by the helical pitch.

Furthermore, while a straight tunneling geometry does not permit a spin-orbit coupling of plane waves through the tunneling barrier, it emerges naturally in a curved geometry. In fact, the derived tunneling spin-orbit coupling indicates that non-collinear momenta of the incoming and outgoing particle waves yield a spin-orbit coupling through the tunnel barrier in general, and is exclusively forbidden for the strictly forward and backward scattering in straight geometries.

Finally, by considering the tunneling current through a tunnel barrier in terms of the transmission rate, it was shown that the transmission comprises three components of which one is independent of angular momentum related processes whereas the other two capture tunneling associated with angular momentum changes. Specifically, the angular momentum independent component capture the conventional transmission in non-magnetic set-up as well as the Julliere tunnel magnetoresistance between collinear ferromagnets. By contrast, the other two components relate mixing of the partial waves tunneling through the barrier and opens for a novel type of magnetoresistance which is only accessible in chiral structures. The set-up can be tested by tunneling between perpendicularly oriented ferromagnets which couple to the transverse tunneling rate and it was, moreover, shown that the set-up is sensitive to the chirality of the tunnel barrier.

It is reasonable to believe that tunneling through curved space may invoke novel descriptions and comprehension of, e.g., chemical reaction and charge transfer processes where angular momentum changes are necessary.

\section{Acknowledgements}
The author acknowledges valuable discussions with R. Naaman and L. Turin. This work was supported by Olle Engkvist Stiftelse.

\bibliography{CISSref}

\end{document}